\documentclass[10pt,conference]{IEEEtran}
\usepackage{amsmath,amssymb}
\usepackage{cite}
\usepackage[T1]{fontenc}
\usepackage{graphicx}
\usepackage{booktabs}
\usepackage{bm}
\usepackage{microtype}
\usepackage[hidelinks]{hyperref}
\newcommand{\F}{\mathbb{F}_2}
\newcommand{\row}{\operatorname{row}}
\newcommand{\rank}{\operatorname{rank}}
\newcommand{\wt}{\operatorname{wt}}

\newcommand{\code}[3]{[\![#1,#2,#3]\!]}
\graphicspath{{figures/}}

\begin{document}
\title{A High-Rate qLDPC Code Encoding 970 Logical Qubits}
\author{\IEEEauthorblockN{Yuliang Xiong\IEEEauthorrefmark{1}, Yicheng Guang\IEEEauthorrefmark{1}, Yueqi Chen\IEEEauthorrefmark{1}, and Xun Gao\IEEEauthorrefmark{2}}
\IEEEauthorblockA{\IEEEauthorrefmark{1}Department of Computer Science, University of Colorado Boulder, Boulder, Colorado 80309, USA}
\IEEEauthorblockA{\IEEEauthorrefmark{2}JILA and Department of Physics, University of Colorado Boulder, Boulder, Colorado 80309, USA}}
\maketitle

\begin{abstract}
Fault-tolerant quantum algorithms operate on hundreds to thousands of logical qubits, so a code should be judged by the failure probability and the physical cost of holding all of them.
Surface codes and bivariate bicycle (BB) codes encode few logical qubits per block, and such a task spans tens to hundreds of blocks.
High-rate pair-partition codes can hold close to one thousand logical qubits in one block, but verified distance lower bounds and task-level evaluations are seldom established for such blocks.
In this work, we present P241, a quasi-cyclic pair-partition code with parameters $\code{2892}{970}{d}$ and weight-12 checks.
We established $d\geq32$ using a symmetry-reduced exhaustive search, and an explicit logical operator of weight 96 gives $d\leq96$.
Under data depolarization at $6.5\%$ with perfect syndromes, P241 held 970 logical qubits in 2892 data qubits with a task failure probability of $1.30\%$, whereas the 144- and 288-qubit BB codes needed 4.03 and 8.07 times as many data qubits and had task failure probabilities of $14.28\%$ and $2.80\%$.
Under circuit-level noise, P241 used 4820 physical qubits including measurement ancillas, the fewest among the five codes compared.
With a relay-BP decoder, we observed zero failures in 4096 samples in each of three noise conditions over six syndrome cycles, which bounds its task failure probability below $0.129\%$ at 95\% confidence.
\end{abstract}

\begin{IEEEkeywords}
Quantum error correction, qLDPC codes, quantum memory, syndrome decoding.
\end{IEEEkeywords}

\section{Introduction}
\label{sec:intro}

\begin{figure*}[t]
\centering
\includegraphics[width=\textwidth]{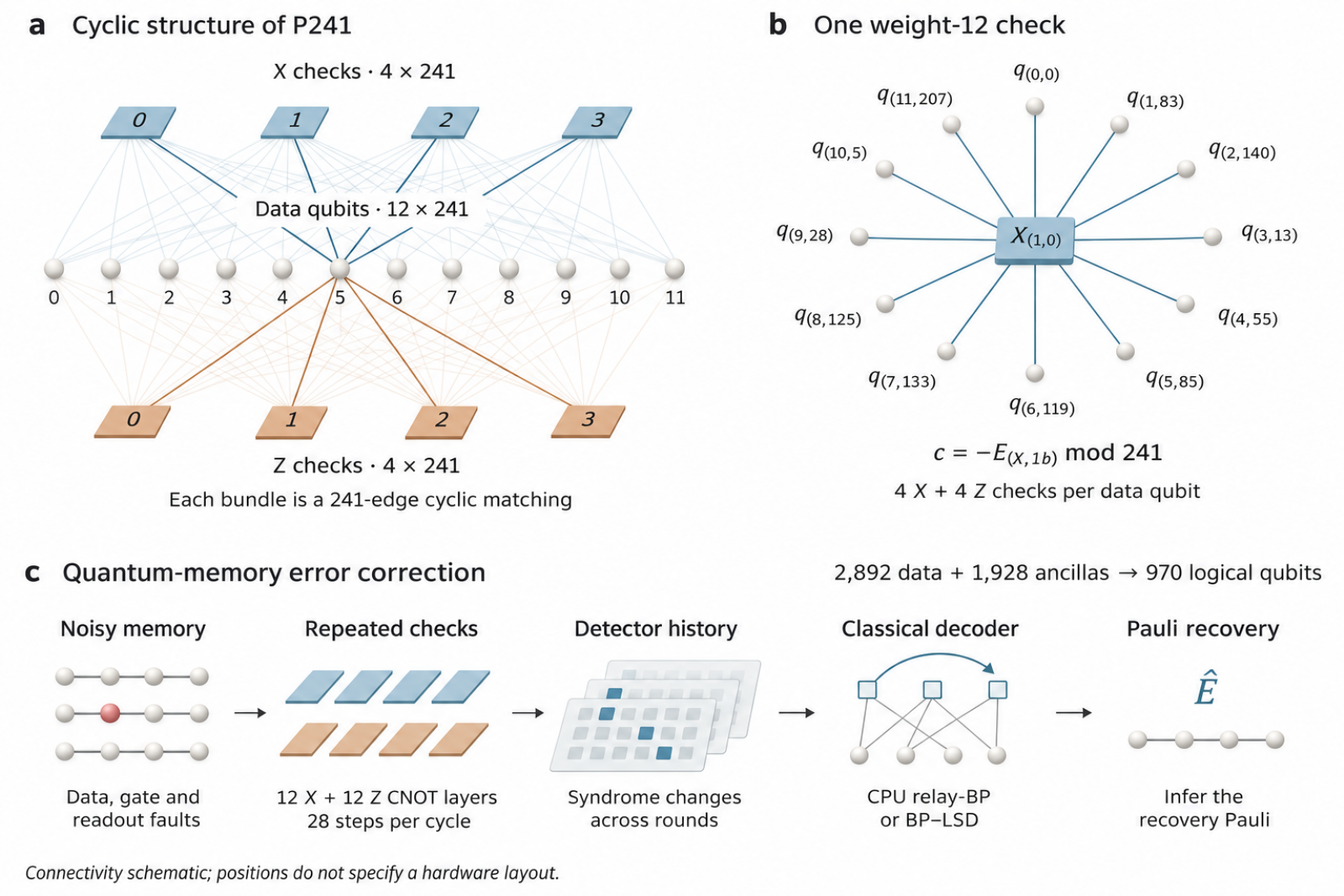}
\caption{Structure and error-correction workflow of P241. (a) The cyclic quotient of the Tanner graph contains 12 data groups and four check groups of each Pauli type. Each node represents 241 vertices, and each line expands to a cyclic matching specified by the exponent matrices. Highlighted bundles show the four $X$- and four $Z$-check incidences of one data group. (b) The exact weight-12 support of $X$ check $(a,r)=(1,0)$, with data coordinates $(b,c)$ and $c=-E_{X,1b}\bmod241$. Node positions indicate connectivity only. (c) Repeated noisy check measurements produce a detector history for classical decoding and Pauli recovery. The displayed detector bits are schematic. The measurement implementation uses 2892 data qubits and 1928 dedicated ancillas, encoding 970 logical qubits.}
\label{fig:overview}
\end{figure*}

Fault-tolerant quantum algorithms operate on hundreds to thousands of logical qubits.
A computation succeeds only if all of these logical qubits survive, and its physical cost includes every code block that holds them.
Therefore, a code should be judged on the task of holding all $K$ logical qubits, by the probability that any of them fails and by the number of physical qubits that the task needs.

Current codes address this task-level objective only in part.
Surface codes~\cite{fowler2012} and bivariate bicycle (BB) codes~\cite{bravyi2024} offer efficient decoding and favorable syndrome-extraction circuits, but they encode only one logical qubit per surface-code patch and 12 per BB block.
A task of several hundred logical qubits therefore spans tens to hundreds of blocks, and each block adds to both the physical cost and the failure probability.

In contrast, pair-partition constructions~\cite{lee2026} use circulant permutation matrices to reach encoding rates at which one block can hold close to one thousand logical qubits.
However, two properties are seldom established for such blocks.
The first is worst-case protection, since verified distance lower bounds remain scarce at this block size.
The second is performance on the task, since existing evaluations mostly report code parameters or native-block failure probabilities and seldom count the decoder and the measurement ancillas at a fixed number of logical qubits.

In this work, we present P241, a pair-partition code block that holds 970 logical qubits, with a verified distance lower bound and a measured performance on the task.
P241 is an explicit instance of the circulant pair-partition framework of~\cite{lee2026} with parameters $\code{2892}{970}{d}$.
It is a quasi-cyclic CSS code~\cite{calderbank1996,steane1996} in which every check has weight 12 and every data qubit participates in four $X$ checks and four $Z$ checks.
Figure~\ref{fig:overview} summarizes its cyclic connectivity and the error-correction workflow.
For worst-case protection, we established $d\geq32$ using a symmetry-reduced exhaustive search, and an explicit logical operator of weight 96 gives $d\leq96$.

For performance on the task, we evaluated P241 as a quantum memory that holds $K$ logical qubits.
For each code, we allocated as many complete blocks as $K$ requires, and measured the probability that any of the $K$ logical qubits fails and the number of physical qubits allocated.
Under depolarizing data noise with perfect syndromes, we compared P241 with surface codes, BB codes, and other pair-partition codes.
Under circuit-level noise with repeated syndrome extraction, we compared it with four other qLDPC codes.

Under data depolarization at $p=6.5\%$ with perfect syndromes, P241 held 970 logical qubits in 2892 data qubits with a task failure probability of $1.30\%$.
In comparison, the 144- and 288-qubit BB codes needed 4.03 and 8.07 times as many data qubits and had task failure probabilities of $14.28\%$ and $2.80\%$.
P241 does not lead at every noise point.
Under circuit-level noise at physical error rates of 0.001 and 0.003, P241 used 4820 physical qubits including measurement ancillas, the fewest among the five codes compared.
With a relay-BP decoder, we observed zero failures in 4096 samples in each of three noise conditions over six syndrome cycles, which bounds its task failure probability below $0.129\%$ at 95\% confidence.

In summary, this work makes three key contributions:
\begin{itemize}
\item We present P241, an explicit $\code{2892}{970}{d}$ pair-partition code block with weight-12 checks, and establish $32\leq d\leq96$.
\item We compare P241 with surface codes, BB codes, and other pair-partition codes on the task of holding 970 logical qubits under data depolarization with perfect syndromes, demonstrating that it needs fewer data qubits and has a lower task failure probability.
\item We evaluate P241 under circuit-level noise with repeated syndrome extraction, in comparison with four other qLDPC codes. The cost advantage of P241 remains after measurement ancillas are counted.
\end{itemize}

\section{Code construction and distance}
\label{sec:code}

\subsection{A circulant pair-partition instance}

Let $P=241$, and define the $P\times P$ permutation matrix $C(e)$ by
\begin{equation}
 C(e)_{r,c}=1\quad\Longleftrightarrow\quad c=r-e\pmod P.
\label{eq:circulant}
\end{equation}
For exponent arrays $E_X,E_Z\in\mathbb{Z}_{241}^{4\times12}$, the two binary check matrices are
\begin{equation}
 H_\mu=\bigl[C(E_{\mu,a b})\bigr]_{a=0,\ldots,3;\ b=0,\ldots,11},
 \qquad \mu\in\{X,Z\}.
\label{eq:checks}
\end{equation}
The full exponent arrays are given in Appendix~\ref{app:exponents}. Each matrix has 964 rows and 2892 columns. Every row contains one nonzero entry in each of the 12 block columns, and every column contains one nonzero entry in each of the four block rows. Thus all checks have weight 12, and each data qubit participates in four $X$ checks and four $Z$ checks.

Commutation follows from the pair-partition constraint. For each pair of block rows $a,b$, the 12 values
\begin{equation}
 E_{X,a j}-E_{Z,b j}\pmod {241},\qquad j=0,\ldots,11,
\end{equation}
can be grouped into equal pairs. Each pair contributes the same circulant matrix twice to the corresponding block of $H_XH_Z^{\mathsf T}$ and therefore cancels over $\F$. Direct binary reconstruction also verifies $H_XH_Z^{\mathsf T}=0$.

Both binary check matrices have rank 961. Consequently,
\begin{equation}
 k=n-\rank H_X-\rank H_Z=2892-961-961=970.
\end{equation}
The resulting rate is $R=970/2892=0.335408$, and the data-qubit cost is $n/k=2.98144$. Table~\ref{tab:parameters} collects the algebraic and measurement parameters. The redundant check rows are retained in the syndrome-extraction circuits, giving 1928 measured checks per cycle.

\begin{table}[t]
\caption{Parameters of P241. Physical qubit counts use one dedicated ancilla per measured check.}
\label{tab:parameters}
\centering
\begin{tabular}{lr}
\toprule
Quantity & Value\\
\midrule
Data qubits $n$ & 2892\\
Logical qubits $k$ & 970\\
Distance interval & $32\leq d\leq96$\\
Encoding rate $k/n$ & $33.5408\%$\\
Circulant size & 241\\
Check-array shape, each side & $4\times12$\\
Binary rank, each side & 961\\
Check weight & 12\\
Column weight, each side & 4\\
Measurement ancillas & 1928\\
Data plus ancilla qubits & 4820\\
Syndrome-cycle duration & 28 time steps\\
\bottomrule
\end{tabular}
\end{table}

\subsection{Distance guarantee}

For this CSS code, the pure logical distances are
\begin{align}
 d_X&=\min_{x\in\ker H_Z\setminus\row H_X}\wt(x),\\
 d_Z&=\min_{z\in\ker H_X\setminus\row H_Z}\wt(z),
\end{align}
and $d=\min(d_X,d_Z)$. We obtain the verified lower bound $d\geq32$ using symmetry-reduced exhaustive search. The search follows the syndrome-guided branch-and-bound approach of Ref.~\cite{lee2026}, with cyclic orbit representatives, stabilizer membership tests, and admissible bounds on the remaining support size. A prefix decomposition distributes the search into independently completed subtrees, and a coverage check verifies that the selected subtrees cover every branch of every required root.

Two structural properties strengthen the exclusion. First, a physical permutation exchanges the complete $X$- and $Z$-check sets, so the two pure logical distances coincide. Second, the all-one vector belongs to each check row space, since summing all 241 rows of any complete block row gives this vector. Every pure logical candidate therefore has even weight. Exhaustive exclusion through weight 30, together with parity, yields $d_X,d_Z\geq32$. An explicit weight-96 vector in $\ker H_Z\setminus\row H_X$ supplies the upper bound. Thus
\begin{equation}
 \boxed{\code{2892}{970}{d},\qquad32\leq d\leq96.}
\label{eq:parameters}
\end{equation}
This guarantees the existence of a recovery correcting any 15 data-qubit Pauli errors, or any 31 known-position erasures.

\begin{figure*}[t]
\centering
\includegraphics[width=\textwidth]{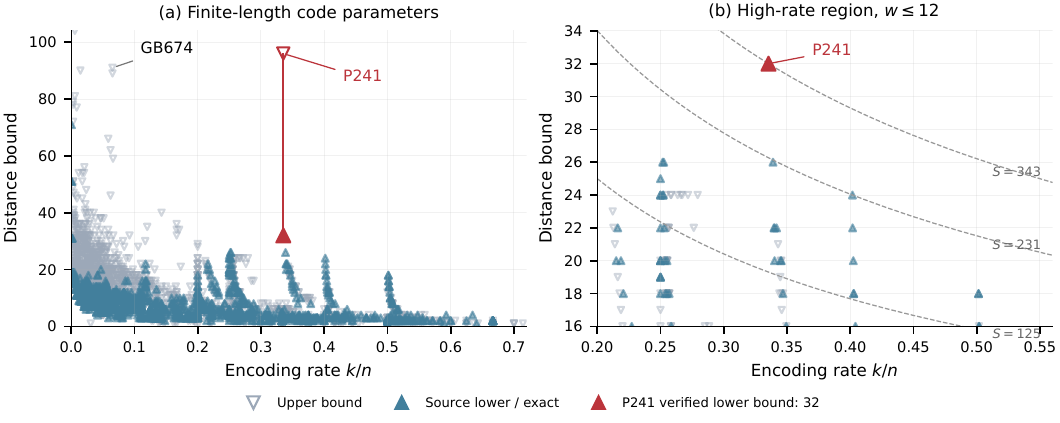}
\caption{Finite-length rate--distance landscape. (a) Collected code records with $n\leq3000$ and maximum check weight $w\leq12$. Upward triangles denote lower bounds or source-reported exact distances, and downward triangles denote upper bounds. The red interval shows $32\leq d\leq96$ for P241. (b) The high-rate region, with contours of $S=(k/n)d^2$. P241 has $S\geq343.46$. Catalogue records are drawn from Refs.~\cite{lee2026,ppdata,challenge}, and their individual evidence categories are retained. The plot compares finite-length parameter records rather than equal-capacity hardware implementations.}
\label{fig:parameters}
\end{figure*}

Figure~\ref{fig:parameters} places P241 in the finite-length parameter landscape. The combination of rate and verified distance gives
\begin{equation}
 S=\frac{kd^2}{n}\geq\frac{970\times32^2}{2892}=343.4578.
\end{equation}
In the collected catalogue restricted to $n\leq3000$, $w\leq12$, and $R>20\%$, the largest other adopted lower-bound score is 231.4332 for the $\code{2230}{896}{24}$ CPM-PP instance. P241 extends this documented lower-bound frontier at a block length that accommodates nearly one thousand logical qubits. The error-correction experiments below determine how this parameter combination performs with concrete decoding procedures.

\section{High-capacity error correction and cross-family benchmarks}
\label{sec:data}

\subsection{Data-noise model and decoding}

We first consider independent depolarizing noise on the data qubits,
\begin{equation}
 \mathcal{D}_p(\rho)=(1-p)\rho+\frac p3(X\rho X+Y\rho Y+Z\rho Z),
\label{eq:depolarizing}
\end{equation}
followed by perfect syndrome measurement and recovery. A frame fails when the residual Pauli acts nontrivially on any logical qubit. Residual stabilizers count as successful recovery. This definition measures the reliability of a complete encoded block and includes both logical Pauli components.

The comparison includes P241, three CPM-PP instances with $(n,k)=(2676,898)$, $(3684,1234)$, and $(2230,896)$, the BB codes $\code{72}{12}{6}$, $\code{144}{12}{12}$, and $\code{288}{12}{18}$~\cite{bravyi2024}, and rotated surface codes $\code{d^2}{1}{d}$ with $d=3,5,7,9,11,15$. The seven qLDPC instances receive the same independent tuning budget over four BP--OSD configurations. The selected configurations use joint-Pauli sum-product BP with either 100 or 200 iterations and a common OSD combination-sweep postprocessor~\cite{roffe2020,lee2026}. P241 uses the 200-iteration configuration. Surface-code results use correlated minimum-weight matching in PyMatching~\cite{higgott2025,pymatching}. Decoder settings and sample counts are specified in Appendix~\ref{app:methods}.

\begin{figure*}[t]
\centering
\includegraphics[width=\textwidth]{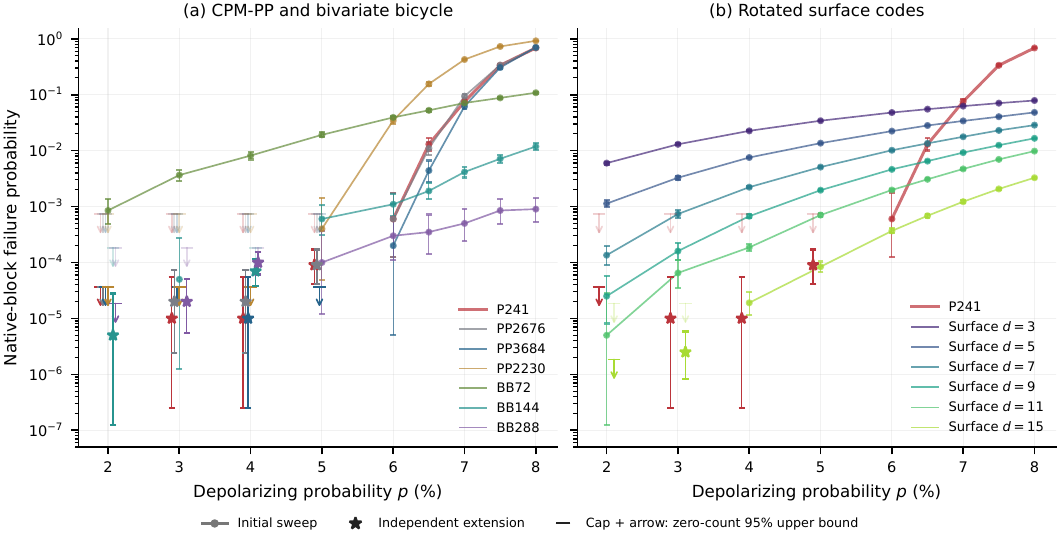}
\caption{Cross-family decoding under independent data depolarization and perfect syndromes. (a) CPM-PP and BB instances with their independently selected BP--OSD configurations. (b) P241 and rotated surface codes decoded with correlated matching. The vertical axis is the native-block probability of any logical Pauli failure. Circles and curves show the initial fixed-size sweep, and stars show independent extensions of initially zero-count conditions. Error bars are exact two-sided 95\% binomial intervals. A horizontal cap with a downward arrow marks a zero-count upper bound. Initial sample counts are 5000 per CPM-PP point, 20\,000 per BB point, and 200\,000 or $10^6$ per surface point. Extensions contain 100\,000, 200\,000, and $2\times10^6$ fresh frames per selected CPM-PP, BB, and surface condition, respectively. Overlapping symbols are slightly displaced horizontally for visibility. Logical capacities differ across native blocks, and Fig.~\ref{fig:cross_resources} converts these measurements to a common task.}
\label{fig:cross_fer}
\end{figure*}

Figure~\ref{fig:cross_fer} shows the native-block failure curves. P241 has 3 failures in 5000 frames at $p=6\%$, 65 at $p=6.5\%$, and 377 at $p=7\%$. Its low-error region is followed by a steep finite-length waterfall. Independent low-noise extensions resolve P241 failure rates of $1/100\,000$ at both $p=3\%$ and $4\%$, and $9/100\,000$ at $p=5\%$. At $p=2\%$, zero failures in 100\,000 fresh samples give a 95\% upper bound of $3.69\times10^{-5}$. The nearby weight-12 CPM-PP instances occupy a similar transition region, while the longer PP3684 instance has a lower observed failure rate at several intermediate noise points. The larger BB and surface instances can achieve very small native-block failure rates, but encode 12 and one logical qubits per block, respectively. To compare quantum memories of the same size, this capacity difference must enter the observable and the resource count.

\subsection{A common 970-logical-qubit task}

Let a code encode $k$ logical qubits, and write the target capacity as $K=mk+r$, where $0\leq r<k$. We allocate $m$ complete blocks and, if $r>0$, one additional block carrying $r$ target logical qubits. All physical data qubits in the additional block are counted. If $q$ is the native-block failure probability and $q_r$ is the probability of an error on any of the selected $r$ logical positions, independent blocks give
\begin{align}
 Q_K&=1-(1-q)^m(1-q_r),\label{eq:task}\\
 N_{\mathrm{data}}(K)&=n\left\lceil\frac Kk\right\rceil.
\label{eq:datacost}
\end{align}
The final factor in Eq.~\eqref{eq:task} is omitted for $r=0$. The partial-block logical basis is fixed before sampling, and $q_r$ is measured directly from the logical error records. We do not infer it by dividing a block failure probability by $k$.

\begin{figure*}[t]
\centering
\includegraphics[width=\textwidth]{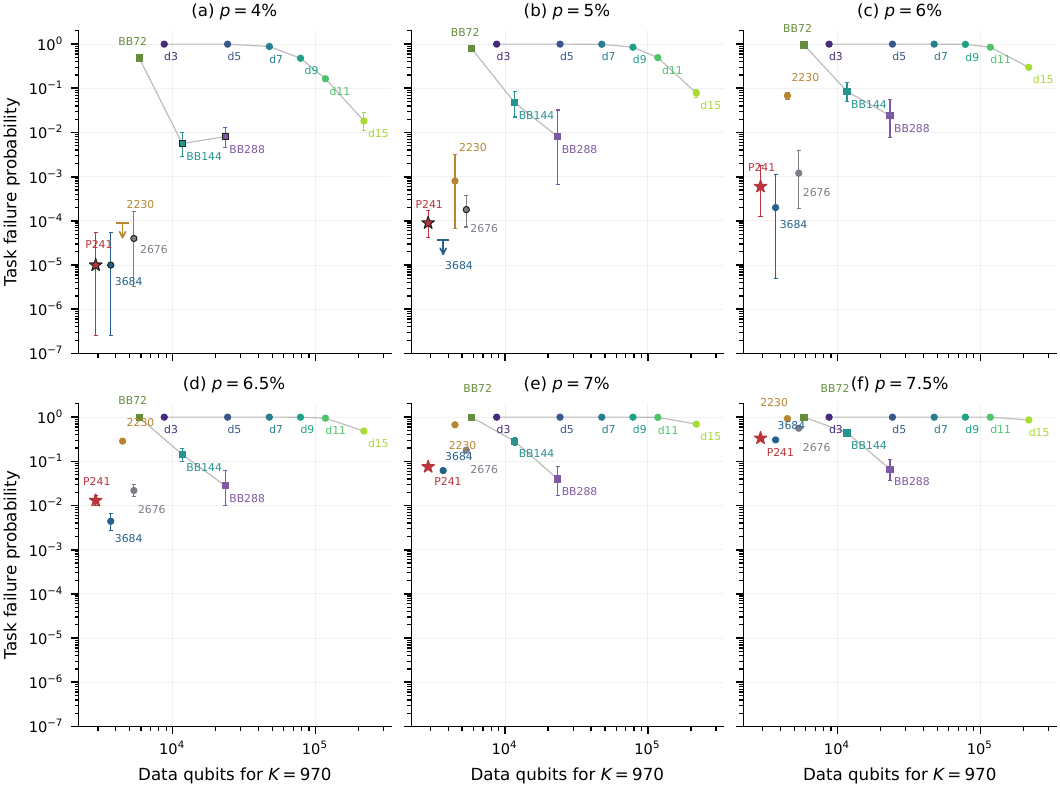}
\caption{Data-qubit cost and failure probability for storing $K=970$ logical qubits under perfect-syndrome depolarizing noise. Panels cover the six noise points $p=4\%,5\%,6\%,6.5\%,7\%,7.5\%$. P241 occupies one block, each BB implementation uses 81 blocks, and each surface-code implementation uses 970 patches. Points and intervals follow Eq.~\eqref{eq:task}, retaining the measured errors on the occupied portion of a partial block. Error bars are conservative pointwise 95\% intervals, and caps with downward arrows are zero-count upper bounds. Where independent extensions are available, the task estimate uses those fresh samples alone, and black marker outlines identify such points. Grey lines connect tested instances within the BB or surface family. Labels 2230, 2676, and 3684 identify the CPM-PP controls. Costs count data qubits in this data-noise experiment.}
\label{fig:cross_resources}
\end{figure*}

Figure~\ref{fig:cross_resources} shows the resulting resource--reliability plane for $K=970$. P241 needs 2892 data qubits. BB144 and BB288 each require 81 blocks, or 11\,664 and 23\,328 data qubits. A distance-15 rotated surface-code implementation uses 970 patches and 218\,250 data qubits. These are factors of 4.03, 8.07, and 75.47 relative to P241. The cost difference is a direct consequence of logical capacity and whole-block allocation.

At $p=6.5\%$, P241 achieves an estimated task failure probability of $1.30\%$ with a 95\% interval of $[1.005\%,1.654\%]$. Table~\ref{tab:cross} gives representative comparisons at the same noise point. BB144 has task failure probability $14.28\%$ and BB288 has $2.80\%$, while the tested distance-15 surface implementation has $48.51\%$. P241 therefore provides a low-cost operating point for storing 970 logical qubits. The full noise sweep also exposes useful tradeoffs. At $p=7.5\%$, BB288 has task failure probability $6.66\%$, compared with $33.52\%$ for P241, at 8.07 times the data-qubit cost. PP3684 provides another tradeoff, reaching $0.44\%$ at $p=6.5\%$ with 27.4\% more data qubits than P241.

\begin{table*}[t]
\caption{A 970-logical-qubit memory under data depolarization at $p=6.5\%$ and perfect syndromes. Intervals are conservative pointwise 95\% confidence intervals for the task failure probability. These entries use the independently selected decoders of Fig.~\ref{fig:cross_fer}.}
\label{tab:cross}
\centering
\begin{tabular}{lrrrr}
\toprule
Code & Allocated blocks & Data qubits & Task FER (\%) & 95\% interval (\%)\\
\midrule
P241 & 1 & 2892 & 1.30 & $[1.005,1.654]$\\
PP3684 & 1 & 3684 & 0.44 & $[0.276,0.665]$\\
BB144 & 81 & 11\,664 & 14.28 & $[9.836,19.76]$\\
BB288 & 81 & 23\,328 & 2.80 & $[0.982,6.133]$\\
Surface $d=15$ & 970 & 218\,250 & 48.51 & $[45.93,51.10]$\\
\bottomrule
\end{tabular}
\end{table*}

\section{Circuit-level quantum memory}
\label{sec:circuit}

\subsection{Repeated noisy syndrome extraction}

We next include errors in the syndrome-extraction circuit. P241 uses one dedicated ancilla for each of its 1928 checks. A cycle contains 12 $X$-check and 12 $Z$-check CNOT layers, together with reset, basis-change, and measurement steps, giving 28 abstract time steps. Every check support is visited once per cycle, and no qubit participates in two gates in the same layer. Initial encoding and the final decoding boundary are ideal, and all intermediate syndrome-extraction operations are noisy.

A CNOT is followed by two-qubit depolarization of total probability $p$, a Hadamard by single-qubit depolarization of probability $p$, and reset and measurement have flip probability $p$. We study both noisy-idle and zero-idle-noise conditions. In the former, each idle live qubit undergoes single-qubit depolarization of probability $p$ per time step. These models use direct check--data interactions and equal-duration abstract time steps.

The short-memory comparison fixes $T=168$ time steps and includes P241, PP3684, GB674 with $(n,k)=(674,44)$, an irregular PP1000 instance with $(n,k)=(1000,200)$, and Mitten300 with $(n,k)=(300,60)$~\cite{challenge,bhardwaj2026}. All cycles have duration 28 except PP1000, whose cycle has duration 24. Hence, every circuit ends at a complete cycle boundary. The mitten interaction ordering is taken from the public schedule~\cite{yarn} and implemented in the same CSS measurement convention. The three conditions are noisy idle at $p=0.001$, and zero idle noise at $p=0.001$ and $0.003$.

\subsection{Decoder dependence at fixed circuit and noise}

Each of the 4096 independent circuit samples per code and condition is decoded twice. The first configuration is normalized min-sum BP followed by localized statistics decoding at order zero (BP--LSD)~\cite{hillmann2024}. The second is a fixed-budget CPU configuration using the public S3-A/B/C stages of the yarn telescoping decoder~\cite{bhardwaj2026,yarn}, denoted CPU relay-BP. Both decode the complete memory history through separate $X$- and $Z$-sector marginal models. The CPU configuration uses BP ensembles and relay attempts, while GPU stages, GARI, and integer-programming stages are disabled. Unresolved syndromes are counted as failures.

\begin{figure*}[t]
\centering
\includegraphics[width=\textwidth]{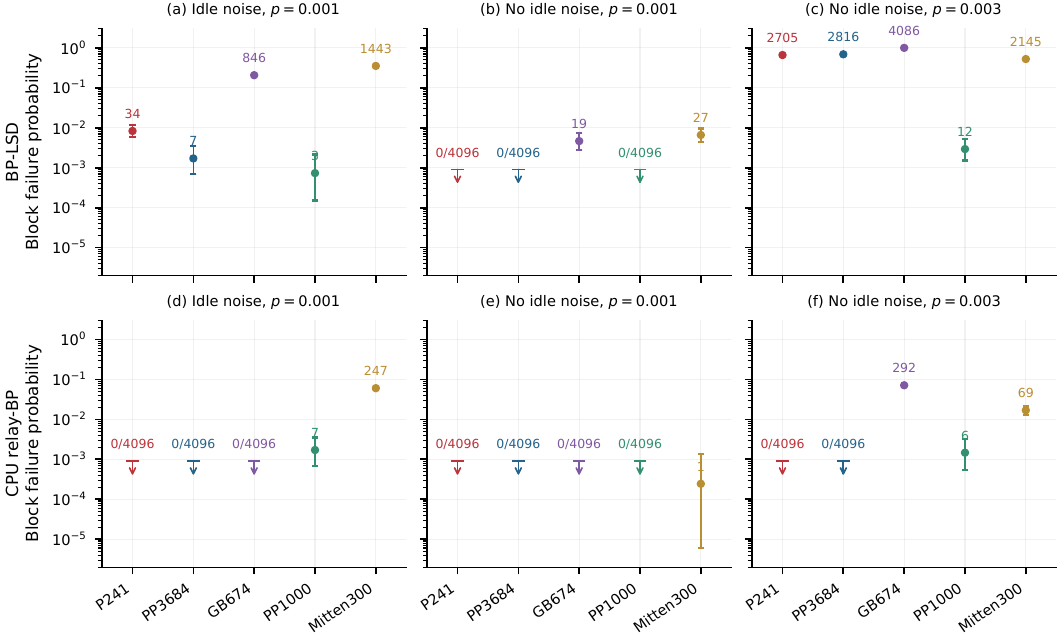}
\caption{Circuit-level decoding at fixed duration $T=168$. Columns correspond to the three specified noise conditions, and rows compare BP--LSD with the fixed-budget CPU relay-BP configuration. Both decoders receive identical physical samples. Numbers above markers are failure counts out of 4096 independent block samples. Intervals are exact two-sided 95\% binomial intervals, and caps with downward arrows denote zero-count upper bounds. The circuit, schedule, and physical prior are held fixed between the two rows.}
\label{fig:circuit}
\end{figure*}

Figure~\ref{fig:circuit} shows a pronounced dependence on the decoder. With no idle noise and $p=0.003$, P241 changes from 2705 failures in 4096 samples under BP--LSD to zero under CPU relay-BP, and PP3684 changes from 2816 to zero. GB674 changes from 4086 to 292, and Mitten300 from 2145 to 69. The same-shot comparison isolates the change in decoding configuration from changes in the physical circuit or noise realization. Nine of the 15 paired decoder comparisons remain significant after Holm correction. PP1000 is already well decoded by BP--LSD in these conditions, illustrating that the benefit is code dependent.

CPU relay-BP produces no observed P241 failures in any of the three conditions. For each condition, zero failures in 4096 samples corresponds to a two-sided 95\% binomial upper bound of $0.0900\%$. All failures observed with this CPU configuration for the other codes are unresolved-syndrome outcomes, rather than converged corrections with the wrong logical action. This identifies additional decoding effort as a concrete route to improved performance for those points. Here we assess the specified CPU configuration and common measurement model. The complete processor protocols and decoding stack of Ref.~\cite{bhardwaj2026} define a different experiment.

\subsection{Memory duration}

To examine accumulation over longer histories, we also simulate the four CPM-PP instances at $T=168,336,672,1344$, using the same BP--LSD configuration throughout this experiment. The initial grid uses 256 independent samples per code, duration, and noise point. Each of its 17 zero-count conditions receives a separate fixed-size extension of 1024 fresh samples. These durations are multiples of both the 24-step and 28-step cycles, eliminating unmatched trailing idle steps.

\begin{figure*}[t]
\centering
\includegraphics[width=\textwidth]{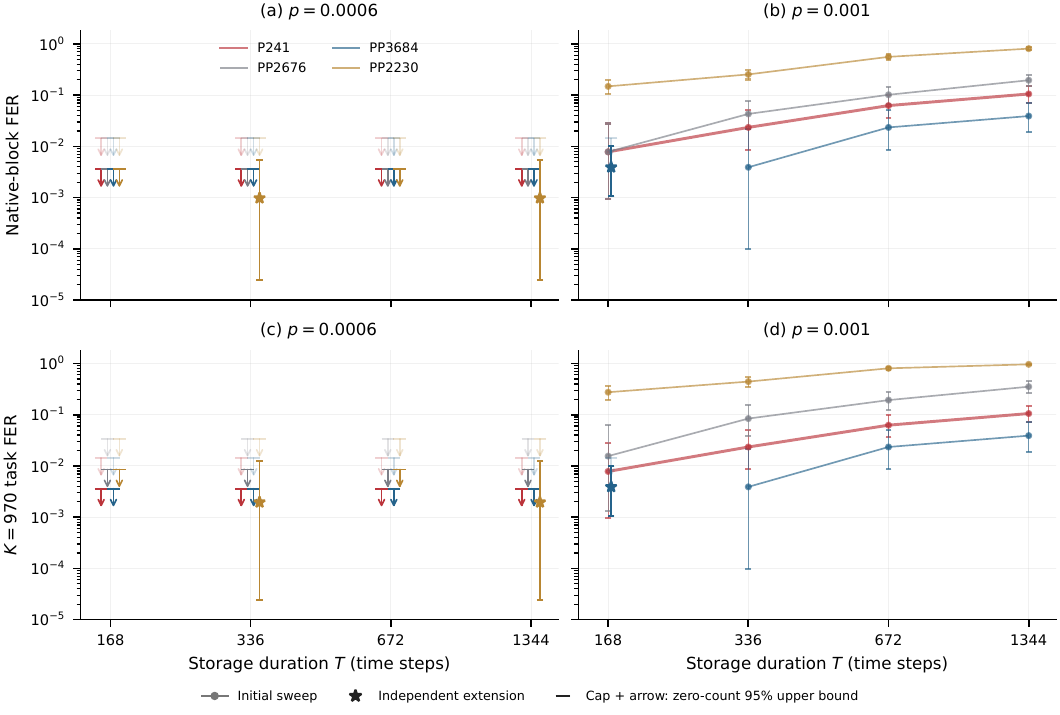}
\caption{Duration dependence under noisy-idle circuit noise and BP--LSD decoding. Top panels show native-block failure probabilities, and bottom panels show the occupied-logical task failure probability for $K=970$, using Eq.~\eqref{eq:task}. Circles and curves show the initial 256-frame grid, and stars show independent 1024-frame extensions. The left and right columns correspond to $p=0.0006$ and $0.001$. Caps with downward arrows mark zero-count upper bounds. Overlapping code markers are slightly displaced horizontally, and all observations lie at the four labeled durations. All circuits contain an integer number of complete syndrome cycles.}
\label{fig:duration}
\end{figure*}

At $p=0.001$, the P241 native-block failure probability rises from $2/256=0.781\%$ at $T=168$ to $27/256=10.55\%$ at $T=1344$ [Fig.~\ref{fig:duration}]. PP2230 has $14.84\%$ and $80.86\%$ at the same endpoints. The P241--PP2230 differences remain significant at all four durations after correcting the complete 24-comparison native-block family. At $T=1344$, PP2676 and PP3684 have native-block estimates of $19.53\%$ and $3.91\%$, and their differences from P241 are not resolved by that corrected comparison. At $p=0.0006$, P241 has zero failures in each of the four independent 1024-frame extensions, tightening the native-block upper bound at each duration from $1.43\%$ to $0.360\%$. PP2230 produces one failure at each of $T=336$ and 1344, while PP3684 produces four failures in its $p=0.001$, $T=168$ extension. The native-block comparisons quoted above use the original fixed-size grid. These results characterize the low-noise region and complement the stronger-decoder results at $T=168$.

\section{Resource--reliability tradeoffs}
\label{sec:resources}

Including dedicated measurement ancillas, P241 requires $2892+1928=4820$ physical qubits per block, or 4.969 physical qubits per logical qubit at full occupancy. For a code with $m_X+m_Z$ measured checks, the corresponding task cost is
\begin{equation}
 N_{\mathrm{phys}}(K)=\left\lceil\frac Kk\right\rceil(n+m_X+m_Z).
\label{eq:physicalcost}
\end{equation}
At a common duration $T$, the qubit--time cost is $T N_{\mathrm{phys}}(K)$. This accounting retains every allocated block and every measurement ancilla.

For the five-code CPU circuit comparison, we use the basis-independent criterion that any logical failure anywhere in an allocated block is a task failure. If $B=\lceil K/k\rceil$, this criterion gives
\begin{equation}
 Q_K^{\mathrm{alloc}}=1-(1-q)^B.
\label{eq:allocated}
\end{equation}
It is conservative relative to the occupied-position criterion of Eq.~\eqref{eq:task}. At $K=970$, P241 and PP3684 each use one block, PP1000 uses five, Mitten300 uses 17, and GB674 uses 23. Their respective physical-qubit counts are 4820, 6140, 9000, 9180, and 31\,004.

\begin{figure*}[t]
\centering
\includegraphics[width=\textwidth]{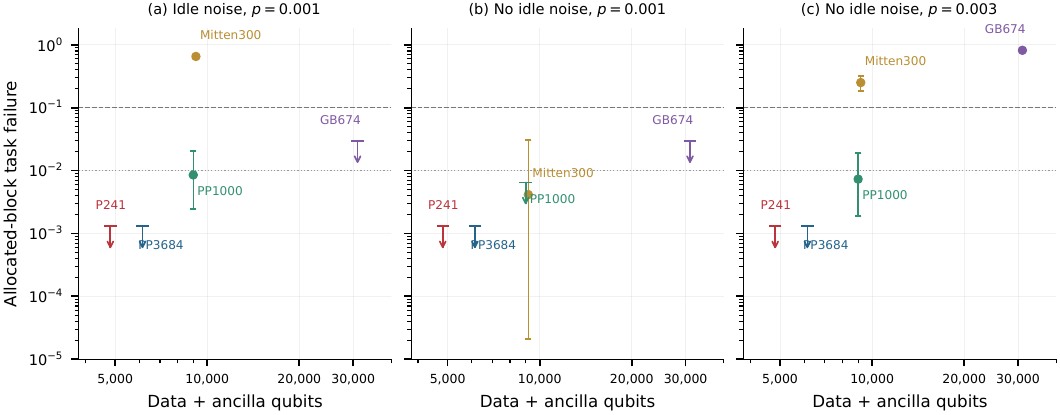}
\caption{Physical-qubit cost and task reliability for $K=970$, $T=168$, and CPU relay-BP decoding. Costs include data and dedicated measurement ancillas. The vertical axis uses the allocated-block criterion of Eq.~\eqref{eq:allocated}. Confidence intervals have simultaneous 95\% coverage across the five codes within each panel. Caps with downward arrows show upper bounds for zero observed failures. Dashed and dotted lines mark 10\% and 1\% task failure probabilities. Independent block allocation changes the task probability but does not increase the number of independently sampled blocks, which is 4096 per code and condition.}
\label{fig:circuit_resources}
\end{figure*}

Figure~\ref{fig:circuit_resources} displays the combined cost and reliability. P241 uses the fewest physical qubits in this five-code set for the 970-logical-qubit task. With zero observed failures, its simultaneous five-code confidence upper bound is $0.129\%$ in each of the three conditions, below a 1\% task-failure target. PP3684 has the same sampled outcome at a larger physical cost. The other candidates incur additional block-allocation overhead, which also amplifies their task failure probabilities and confidence bounds.

To make resource selection explicit, we evaluate $K=60,200,512,970,1234,5000$ and a common 10\% task-failure screening target. A candidate qualifies when the upper endpoint of its simultaneous confidence interval is at most 10\%. Table~\ref{tab:capacity} gives the lowest-cost qualified candidate in the five-code CPU comparison, and the selected code is the same in all three physical-noise conditions. P241 is selected at $K=512$, 970, and 5000. Mitten300 is selected for 60 logical qubits, PP1000 for 200, and PP3684 for 1234. The larger circuit sample also resolves the stricter 1\% target. At $K=512$, 970, and 5000, P241 remains the lowest-cost qualified candidate in all three conditions. Its simultaneous task upper bound is $0.773\%$ at $K=5000$, where six blocks are allocated. At $K=200$ and 1234, PP1000 and PP3684 retain their respective selections. For $K=60$, the 1\% target selects PP1000 under noisy idle at $p=0.001$ and zero idle noise at $p=0.003$, while Mitten300 remains the lowest-cost choice under zero idle noise at $p=0.001$.

\begin{table}[t]
\caption{Lowest physical-qubit cost among the five CPU circuit candidates satisfying the 10\% allocated-block task-failure criterion with simultaneous 95\% confidence. The result is identical across the three $T=168$ noise conditions. Except for $K=60$, these choices also minimize cost under the stricter 1\% target.}
\label{tab:capacity}
\centering
\begin{tabular}{rrr}
\toprule
Target $K$ & Selected code & Physical qubits\\
\midrule
60 & Mitten300 & 540\\
200 & PP1000 & 1800\\
512 & P241 & 4820\\
970 & P241 & 4820\\
1234 & PP3684 & 6140\\
5000 & P241 & 28\,920\\
\bottomrule
\end{tabular}
\end{table}

The capacity dependence has a simple structural explanation. Whole-block allocation produces steps in the physical cost as $K$ crosses a code's logical capacity. P241 and PP3684 have almost identical full-occupancy costs, 4.969 and 4.976 physical qubits per logical qubit, but different block sizes. P241 fills a 970-logical-qubit task exactly, and PP3684 fills a 1234-logical-qubit task exactly. The useful outcome is therefore a capacity-resolved choice of memory block, with P241 providing an efficient option over several of the tested task sizes.

\section{Discussion and conclusion}
\label{sec:discussion}

P241 combines a rate of $33.54\%$, weight-12 checks, and a verified distance of at least 32 in one explicit code block. Its compact circulant representation makes the construction reproducible, while its logical capacity makes it relevant to memories holding hundreds of qubits. The distance guarantee establishes worst-case data-error protection, and the simulation results characterize the performance delivered by concrete decoding and measurement procedures.

The cross-family data-noise experiments show why logical capacity is central to resource evaluation. A large high-rate block can offer an attractive task-level operating point even when a smaller code has a lower native-block failure probability. At $p=6.5\%$, P241 stores 970 logical qubits with an estimated failure probability of $1.30\%$ using 2892 data qubits. The circuit-level experiments extend this analysis to noisy syndrome extraction and a 4820-qubit dedicated-ancilla implementation. With CPU relay-BP, the independent 4096-frame circuit replication places the 970-logical-qubit task below a 1\% failure target in all three tested noise conditions. The substantial change in accessible operating regime with decoder choice motivates continued development of code-aware decoding on this concrete instance.

The resulting picture is a high-capacity quantum-memory block with a verified distance guarantee and identifiable resource advantages at finite task sizes. Further work can build directly on its explicit structure by optimizing the measurement schedule under physical timing and connectivity constraints, developing longer-history relay decoding, and constructing logical operations compatible with its high encoding rate. The matrices and benchmarks provided here furnish a fixed reference point for those developments.

\section*{Data availability}
The exponent matrices are included below. The accompanying manuscript source package contains the machine-readable exponent file, the aggregate statistics used in the six performance figures, their source identifiers and hashes, and the scripts that regenerate the figures. The original experiments retain separate frozen configurations, random streams, and completion records.

\appendices
\section{Explicit exponent matrices and distance calculation}
\label{app:exponents}

With the circulant convention of Eq.~\eqref{eq:circulant}, the exponent matrices are
\begingroup
\footnotesize
\setlength{\arraycolsep}{1.3pt}
\begin{align}
E_X&=\begin{pmatrix}
0&0&0&0&0&0&0&0&0&0&0&0\\
0&158&101&228&186&156&122&108&116&213&236&34\\
0&39&70&147&125&232&18&146&142&22&86&199\\
0&13&235&139&67&148&72&36&220&101&112&61
\end{pmatrix},\\
E_Z&=\begin{pmatrix}
0&34&146&112&224&17&224&146&0&17&112&34\\
0&86&174&189&36&122&122&36&189&174&86&0\\
0&21&220&22&236&69&0&21&220&22&236&69\\
0&142&106&61&213&182&106&182&142&213&0&61
\end{pmatrix}.
\end{align}
\endgroup
Data coordinates are ordered by block column and then by circulant residue. The pair-partition constraint can be verified for each of the 16 pairs of block rows by grouping equal exponent differences. Independent binary elimination gives rank 961 on each side. The physical $X/Z$ exchange is checked against the complete row sets, and the upper-bound witness is tested for zero syndrome and nonmembership in the stabilizer row space.

The distance search stores a selected support, a forbidden support, and the syndrome induced by the selected variables. At a nonzero syndrome it branches on a check with a small set of admissible neighboring variables. Earlier choices are forbidden in later siblings, which makes the branches disjoint. Lower bounds on the additional support include the unsatisfied-check count divided by the maximum available column degree, and packings of unsatisfied checks with disjoint admissible-variable sets. These bounds prune a branch only when it cannot reach zero syndrome within the target weight.

At zero syndrome, the candidate is classified by stabilizer membership. Stopping at this point is sufficient when excluding a minimum-weight logical operator. If a minimum-weight nontrivial logical support contained a proper nonempty zero-syndrome subset, either that subset would itself be a shorter logical operator or it would be a stabilizer and its removal would leave a shorter logical operator. Both possibilities contradict minimality. The search can therefore use irreducible zero-syndrome branches.

Cyclic translation maps a nonempty support to a representative anchored at residue zero in one of the 12 block columns. Prefix splitting partitions these rooted searches, and the coverage verifier reconstructs the parent--child relations and complete branching choices. The calculation thus combines a finite exhaustive kernel with an independently checked partition of its search domain. Parity and the physical $X/Z$ exchange then promote the pure-$X$ exclusion to the full Pauli lower bound in Eq.~\eqref{eq:parameters}.

\section{Decoding, sampling, and statistical inference}
\label{app:methods}

\subsection{Perfect-syndrome data experiments}

Joint-Pauli BP uses the single-qubit prior $\psi_{00}=1-p$ and $\psi_{10}=\psi_{01}=\psi_{11}=p/3$, allowing information from the two CSS sectors to constrain the same Pauli variable. The implementation uses flooding updates, log-likelihood clipping at $\pm30$, and early termination when both syndromes are matched. OSD-CS60 is applied to unmatched components using the final marginal reliabilities. Its candidate set contains all free-variable single flips and double flips among the first 60 ranked free variables, truncated when fewer free variables are present.

For each qLDPC code, the tuning menu contains joint BP with 100 or 200 iterations and separate normalized min-sum BP with parallel or serial updates, all with the same CS60 postprocessor. Each candidate receives 256 shared tuning frames at each of $p=4\%,6\%,7.5\%$. Selection minimizes total failures, with a fixed menu order resolving ties. These streams are separate from the final sampling. P241, PP2676, and BB72 select joint200, while PP3684, PP2230, BB144, and BB288 select joint100.

The initial cross-family grid is $p=2\%,3\%,4\%,5\%,6\%,6.5\%,7\%,7.5\%,8\%$. Each CPM-PP point uses 5000 frames and each BB point uses 20\,000. Surface matching uses 200\,000 frames at the first two points and one million at the other points. The 22 conditions with no observed failure in the selected-decoder sweep receive independent extensions of 100\,000 frames per selected CPM-PP point, 200\,000 per selected BB point, and two million per selected surface point, totaling 6.5 million fresh frames. These extensions use the frozen selected decoders and new random streams. Surface noise is sampled from the four-valued Pauli distribution directly. The matching model retains the correlated $X/Z$ components of $Y$ errors. Its decomposition into independent binary Pauli mechanisms uses $r=(1-\sqrt{1-4p/3})/2$, for which $r(1-r)=p/3$.

An independent denser CPM-PP experiment used joint100 with 20\,000 samples in the low-error region. It gave P241 13 failures at $p=6\%$, corresponding to $0.065\%$ with a 95\% interval of $[0.0346\%,0.111\%]$. At $p=6.5\%$, that experiment gave P241 and PP2676 rates of $0.84\%$ and $1.47\%$, while the independent cross-family joint100 samples gave $1.32\%$ and $1.12\%$. The two batches are retained separately. Replay of their saved failure frames reproduces the decoding classifications. The main cross-family figures retain the independently selected configurations. Initial and extension streams are identified separately.

\subsection{Circuit decoders and validation}

BP--LSD uses parallel normalized min-sum with 50 iterations and scale 0.8, followed by order-zero localized statistics decoding. Ties are resolved deterministically by fault-column and cluster indices. CPU relay-BP uses the public S3-A/B/C implementation with a fixed common budget of three standalone BP variants with 100 iterations, two relay variants with eight runs and 60 iterations, and two sequential configurations with two seeds and 100 iterations. The exact settings are retained with the experiment records. Both configurations use sector-marginal detector models over the full memory history.

The initial short-memory study used 512 samples per code and condition. The circuit results presented here use a separate balanced replication, in which each of the five codes and three conditions has 64 batches of 64 samples, totaling 61\,440 independent physical samples and 122\,880 paired decoder evaluations. The duration experiment begins with 256 samples for each of four codes, four durations, and two error probabilities. Its 17 initially zero-count conditions each receive 1024 independent fresh samples, totaling 17\,408 extension frames. Every extension budget is fixed before its sampling starts and is completed regardless of the observed failures. The initial sweeps, independent extensions, and short-memory replication use distinct random streams.

Validation includes CSS commutation, ranks, canonical logical pairing, residual-syndrome checks, and independent stabilizer-space classification. Circuit fault mechanisms are compared with Stim~\cite{gidney2021}, and physical fault tapes are also propagated independently to check detector events and logical labels. Decoder validation uses small-code enumeration, independent BP implementations, and reference/native implementation comparisons. These checks bind the reported outcomes to fixed matrices, noise conventions, and recovery criteria.

\subsection{Confidence intervals and task probabilities}

Native-block intervals are exact two-sided 95\% binomial intervals. Initial observations determine which data-noise and duration conditions are extended, and confidence intervals for an extension use only its independent fresh samples. Initial and extension outcomes are not pooled into a fixed-sample estimate. The circuit figures use the balanced fresh replication throughout. If a task depends on both $q$ and $q_r$ in Eq.~\eqref{eq:task}, we use two 97.5\% marginal intervals and propagate their joint rectangle through the monotone task map. For the five-code circuit resource decisions, Bonferroni allocation gives simultaneous 95\% coverage over the codes within each fixed capacity, condition, and decoder. The primary allocated-block criterion depends only on $q$. The effective statistical sample size remains the number of simulated blocks, not the number of blocks deployed in the target task.

Paired decoder comparisons use exact McNemar tests with Holm correction over 15 short-circuit conditions. The duration comparisons use the original 256-frame grid and its separately specified family of 24 native-block Fisher tests. Zero observed failures are plotted at confidence upper limits. In particular, 0/4096 gives a pointwise upper endpoint of $0.0900\%$, and the five-code simultaneous rule gives $0.129\%$. For the duration extensions, 0/1024 gives a pointwise upper endpoint of $0.360\%$. The finite-budget resource decisions in Sec.~\ref{sec:resources} use these intervals directly.

\section{Fixed-weight errors and erasures}
\label{app:erasures}

Additional experiments characterize the error-support structure. Fixed-weight Pauli errors select $w$ distinct data positions uniformly and assign $X$, $Y$, or $Z$ with equal probability. A common joint100--CS60 configuration receives marginal prior $p=w/n$. An initial grid uses 2000 samples per code and weight, and a separately frozen common-fraction grid adds independent samples around the transition region. At target fraction $7.25\%$, P241, PP2676, PP3684, and PP2230 have observed failure rates of $1.70\%$, $3.20\%$, $0.65\%$, and $65.95\%$, respectively.

For known-position erasures, recoverability is decided exactly by checking whether the erased support contains a nontrivial logical operator. Each code uses 5000 independent random permutations of its data positions, and the erased prefix is increased until recoverability first fails. The median first-failing prefix is 950 positions for P241, 878 for PP2676, 1211 for PP3684, and 633 for PP2230. As fractions of block length, these values are $32.85\%$, $32.81\%$, $32.87\%$, and $28.39\%$. The three weight-12 instances have similar normalized random-erasure transitions.

The distance guarantee addresses a complementary worst-case question. A weight-24 logical operator of PP2230 can be divided into two weight-12 Pauli errors with the same syndrome and different logical action. The saved directed tests confirm this ambiguity for both pure-$X$ and pure-$Z$ examples. In P241, $d\geq32$ excludes such an ambiguity between any pair of errors of weight at most 15. Random-support experiments and distance certification therefore describe distinct, useful aspects of the same memory block, namely typical-error performance and guaranteed protection against all sufficiently small supports.

\bibliographystyle{IEEEtran}
\bibliography{references}
\end{document}